\documentclass[11pt,a4paper]{article}
\usepackage[T1]{fontenc}
\usepackage{lmodern}
\usepackage[margin=31mm,top=25mm,bottom=27mm,heightrounded]{geometry}
\usepackage{microtype}
\usepackage{amsmath,amssymb,amsthm,booktabs,graphicx,array}
\usepackage{algorithm,algpseudocode}
\usepackage[font=small,labelfont=bf]{caption}
\usepackage[numbers,sort&compress]{natbib}
\usepackage{xurl}
\usepackage[hidelinks]{hyperref}
\usepackage{bookmark}

\theoremstyle{plain}
\newtheorem{theorem}{Theorem}
\newtheorem{lemma}[theorem]{Lemma}
\newtheorem{corollary}[theorem]{Corollary}
\newcommand{\lgx}{\log_2}
\providecommand{\bibcommenthead}{}
\hypersetup{pdftitle={Tight Comparison Bounds for Stable Sorting with Predicted Repetitions and Bounded Lookahead},pdfkeywords={stable sorting, online algorithms, algorithms with predictions, comparison complexity, adaptive sorting, lower bounds},pdfauthor={Shunqi Lu}}
\title{\bfseries Tight Comparison Bounds for Stable Sorting with Predicted Repetitions and Bounded Lookahead}
\author{Shunqi Lu\\[.4em]
  \small School of Artificial Intelligence, Capital University of Economics and Business\\
  \small No.~121 Zhangjialukou, Huaxiang, Fengtai District, Beijing 100070, China\\[.2em]
  \small Corresponding author: \href{mailto:32023210246@cueb.edu.cn}{\nolinkurl{32023210246@cueb.edu.cn}}\\
  \small ORCID: \url{https://orcid.org/0009-0005-8251-2070}}
\date{}

\begin{document}
\maketitle

\begin{abstract}
With a strict comparator, verifying $x=y$ takes two comparisons. We study stable sorting under prefix deadlines: the order of the first $i$ records must be determined before any record beyond position $i+L$ is compared. An untrusted schedule predicts, for each later record, which of the first $q$ records shares its key. Even with correct predictions, schedules with equal label frequencies can require $n+o(n)$ or $2n-o(n)$ comparisons. A packing quantity explains this gap: for each label $c$, let $P_c$ be the largest number of its predicted positions pairwise more than $L$ apart. With at most $e$ wrong predictions and $Q=q+e$, the optimal worst-case comparison count is $n-1+\lgx(Q!)+\sum_c P_c-\mathbf{1}_{e=0}\min_c P_c+O(Q)$ for every schedule and lookahead $L$. The lower bound counts deadline-forced cycles in the comparison graph. The algorithm verifies all predicted equalities except for the largest key, whose records it only checks to be nondecreasing; one early new maximum cancels this saving. Without a schedule, a sorter can learn a repeated permutation from the keys; at zero lookahead, one new maximum raises its leading coefficient from $2-1/q$ to $2$. If each key's successor is predicted from its previous occurrence with $E$ mistakes, lookahead $\lceil\sqrt n\,\rceil$ suffices for $n+o(n)$ comparisons when $q(E+1)=o(n)$, while $o(\sqrt n)$ forces $2n-o(n)$. On two 32,768-record inputs, our implementation is within 3 and 7 comparisons of the optimum.
\end{abstract}


\section{Introduction}
Suppose a stream is expected to revisit the same keys, and a predictor names, for each new record, the earlier record whose key it repeats. With a strict comparator, one comparison cannot confirm such a prediction: a false answer to $x<y$ certifies only $y\le x$, and equality needs a second comparison in the other direction. A stable sorter that must remain correct when predictions fail therefore pays for checking them, even when the predictor is perfect. How much it pays depends on \emph{when} the order of earlier records must be known. This paper determines that dependence, up to an additive term linear in the number of distinct keys.

The usual measures, label frequencies and the number of wrong predictions, do not determine this cost. Take $q$ equally frequent labels and let the sorter look $q-1$ records ahead. One schedule places the occurrences of each label in a long block; the other interleaves them, with a final swap so that the schedule is not exactly periodic. Both schedules have the same label frequencies, and both may be correct at every position. Yet, for growing $q$ with $q\log q=o(n)$, the first admits $n+o(n)$ comparisons and the second forces $2n-o(n)$ (Corollary~\ref{cor:template-separation}).

\begin{figure}[tb]\centering\includegraphics[width=119mm]{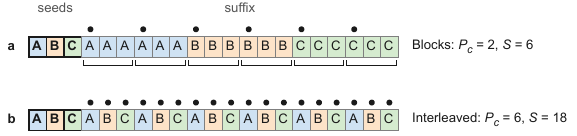}
\caption{Occurrence packing for $q=3$ labels and lookahead $L=2$, on two schedules with the same label frequencies. Positions 1--3 are the seeds. A filled dot marks a selected position, and a bracket marks the group of $L+1$ positions that starts there. \textbf{a}~Blocks: each label has $P_c=2$, so $S=\sum_cP_c=6$. \textbf{b}~Interleaved: every occurrence is selected, so $P_c=6$ and $S=18$. The theorem charges $S-\min_cP_c$ comparisons beyond $n-1$ and the ranking cost: 4 and 12 here}\label{fig:packing}
\end{figure}

The gap is explained by an elementary packing quantity (Fig.~\ref{fig:packing}). For each label $c$, select as many of its positions as possible so that consecutive selected positions are more than $L$ apart, and let $P_c$ be their number. Theorem~\ref{thm:packing} shows that the optimal cost is $n-1$, plus the cost $\lgx(Q!)$ of ranking the distinct keys, plus $\sum_c P_c$, minus $\min_c P_c$ when every prediction is correct. The subtracted term has a simple reason: a new record with the largest key only has to be placed after the previous record with that key, so one comparison suffices, and whether it equals the seed can be left open. A single exceptional key larger than all seeds removes this saving for the rest of the input.

Our contributions are as follows.
\begin{itemize}
\item Theorem~\ref{thm:packing} (Sections~\ref{sec:alg} and~\ref{sec:graph}) gives matching bounds for every schedule, every lookahead $L$ and every number $e$ of wrong predictions, up to an absolute $O(q+e)$ term. The algorithm does not need to know $e$ and uses $O(n)$ extra words; the lower bound also holds for randomized sorters.
\item Theorem~\ref{thm:sharp} (Section~\ref{sec:period}) drops the schedule: a sorter learns an unknown repeated permutation from the keys themselves, and its optimal cost decreases as a staircase in $L$. At $L=0$, one early new maximum raises the leading coefficient from $2-1/q$ to $2$.
\item Theorem~\ref{thm:threshold} (Section~\ref{sec:threshold}) proves a square-root threshold for a predictor that guesses each key's successor from its previous occurrence: $\lceil\sqrt n\,\rceil$ lookahead suffices for $n+o(n)$ comparisons, and lookahead $o(\sqrt n)$ forces $2n-o(n)$.
\item Experiments (Section~\ref{sec:experiments}) with complete implementations, which Online Resource~1 reruns with a single command, match the predicted costs exactly on clean schedules and come within 20 comparisons of lower bounds computed for each input.
\end{itemize}

The setting combines online stable sorting~\cite{otGagieNekrich}, which is our case $L=0$, with untrusted predictions in the spirit of learning-augmented sorting~\cite{certbaicoester}. Section~\ref{sec:related} relates the results to multiset sorting, adaptive sorting and sorting under partial information.

\section{Model}\label{sec:model}
Records occupy positions $1,\ldots,n$, and a record's position is its source ID. Keys are opaque elements of an arbitrary total preorder, and the only key operation is the strict predicate $x<y$. A false answer certifies $y\le x$; equality requires two answers. The stable order breaks ties by source ID. Source IDs, advice and pointers are handled by word operations and cost no comparisons. A word holds an index, a pointer or a counter bounded by $n^{O(1)}$. We measure comparisons, word operations and extra words separately.

\paragraph{Deadline.} In a given transcript, let $T_i$ be the moment just before the first comparison that involves a position greater than $i+L$, or the end of the run if there is no such comparison. At $T_i$, every key assignment consistent with the answers so far must induce the same stable order on positions $1,\dots,i$. Later records may still be inserted between them. Certification is a property of the transcript: the sorter keeps the certified order implicitly and outputs only the final order. At $L=0$ the deadline is online stable insertion, and $L=n-1$ allows arbitrary access.

\paragraph{Schedule.} The sorter may read a schedule $w$ of length $n$ whose first $q$ entries are the labels $1,\ldots,q$, in this order. Positions $1,\ldots,q$ are the \emph{seeds}, and positions $q+1,\ldots,n$ form the \emph{suffix}. For $i>q$, $w_i=c$ predicts that record $i$ has the same key as seed $c$. Labels carry no rank information: $w$ is the same for every ordering of the seed keys. The sorter must be correct on every input, including inputs whose seeds repeat. Its cost is measured on the family of inputs with distinct seeds and at most $e$ suffix positions whose keys differ from the prediction; such a substituted key is arbitrary and may be new. The value of $e$ is hidden from the algorithm, and every equality must be verified by comparisons. For fixed $w$, let $T_w(n,e,L)$ be the minimum, over deterministic stable sorters that are correct on all inputs and meet the deadline, of the maximum number of comparisons on this family.

\begin{theorem}[Occurrence packing]\label{thm:packing}Let $2\le q\le n$, $0\le e\le n-q$ and $0\le L<n$. For each label $c$, let $P_c$ be the largest number of suffix positions labelled $c$ that are pairwise more than $L$ apart. Put $Q=q+e$ and $S=\sum_cP_c$. Then
\[
 T_w(n,e,L)=n-1+\lgx(Q!)+S-\mathbf{1}_{\{e=0\}}\min_c P_c+O(Q),
\]
where the constant in $O(Q)$ is absolute: it depends on none of $n$, $q$, $e$, $L$ and $w$. A single deterministic sorter attains the upper bound with $O(n+Q\log^2(Q+1))$ word operations on the family and $O(n)$ extra words. The lower bound also holds for the expected cost, on a worst input, of randomized sorters that are always correct.\end{theorem}

For fixed $q$ and $e$, the error term is a constant number of comparisons, uniformly in $n$, $w$ and $L$. Section~\ref{sec:alg} gives the algorithm. Section~\ref{sec:graph} proves the lower bound: a graph lemma counts the comparisons that the deadlines force, and the cost of ranking adds to them. Both directions hold for arbitrary schedules.

\section{Algorithm}\label{sec:alg}
This section proves the upper bound of Theorem~\ref{thm:packing}. A certified stable order need not reveal which keys are equal. The algorithm uses this freedom for one label only, the label of the largest seed; every other accepted prediction is verified as an equality.

\paragraph{Grouping.}
The algorithm first inserts the $q$ seeds, in source order, into an ordered dictionary of keys. Each node stores a representative record and the list of records with its key, in source order. If two seeds are equal, the algorithm sorts the whole input with the dictionary. Otherwise every label has a representative, certified by comparisons. For each label $c$, take its earliest ungrouped suffix position $t$ and form a group from $t$ and all other ungrouped positions labelled $c$ in $[t,t+L]$. Repeating this forms exactly $P_c$ groups for label $c$: the group starts are pairwise more than $L$ apart, and a set with that separation contains at most one position of each group. One scan over the per-label occurrence lists builds all groups in $O(n)$ word operations.

\begin{lemma}[Equality repair]\label{lem:packing-peel}
Let $a$ be a record, and let $b\ge1$ further records be predicted to have the key of $a$. Then $b+1$ strict comparisons, followed by at most $5k$ more, determine which of them match $a$, where $k$ is the (unknown) number of mismatches.
\end{lemma}
\begin{proof}
Place $a$ and the $b$ records on a circle, and ask for each record whether its key is smaller than that of its predecessor on the circle. If every answer is false, all keys on the circle are equal. Otherwise, cut the circle before every descent; each resulting segment is nondecreasing. In each segment, peel from the left the records with keys below that of $a$, and from the right those with keys above it, stopping on each side at the first failed test, at $a$ itself or at the end of the segment. If records remain, the first has a key at least that of $a$, the last a key at most that of $a$, and the segment is nondecreasing, so all of them equal $a$. Each successful peel removes a distinct mismatch. Each descent involves a mismatch, and each mismatch is involved in at most two descents, so there are at most $2k$ segments, each with at most two stopping tests. The extra cost is therefore at most $k+4k$.
\end{proof}

\paragraph{Top chain.}
Let $M$ be the largest seed key and $m$ its label. For every other label, the algorithm tests a group with Lemma~\ref{lem:packing-peel} when the group's earliest record is the next to be committed, stores a match or mismatch tag at every tested position, and commits records in source order. Records labelled $m$ are handled without groups. The algorithm keeps a chain that starts at the most recent record known to equal $M$. When the next record $x$ is labelled $m$, it asks whether $x$ is smaller than the last record of the chain; a false answer appends $x$. Until the first failure, every other committed suffix record has a verified key equal to a seed below $M$, and the chain is nondecreasing from $M$, with ties in source order. Together these facts certify the stable order of the whole committed prefix, even after the chain has risen above $M$.

\paragraph{Alarm.}
The first failed chain link, or the first mismatch tag due for commitment, triggers a single permanent switch. The algorithm peels the chain from its right end, removing records whose keys exceed $M$, and stops at the first failed test or at the start of the chain. By monotonicity the remaining chain records equal $M$, and they join the list of $M$. The peeled records are genuine substitutions; the algorithm inserts them into the dictionary in source order. Their certified order stays the same: the switch only adds equality information. From the first uncommitted position on, the algorithm applies Lemma~\ref{lem:packing-peel} to every label, including $m$, keeps all tags already obtained, and looks up only verified mismatches in the dictionary. The record that caused a failed link may itself equal $M$, so it is processed by the same rule. If no alarm occurs, the output consists of the lists of the lower keys followed by the chain, with its first record counted once.

\paragraph{Deadlines.}
A group opened at position $t$ compares only positions up to $t+L$, and peeling the chain compares only earlier positions. After each commitment, the committed prefix has an order that is valid for every input consistent with the answers. Hence, when the algorithm first compares a position beyond $i+L$, all records through $i$ are already certified, and termination certifies them otherwise. This holds whatever the quality of the advice.

\paragraph{Cost.}
Each suffix record pays for one chain link or one circle edge of Lemma~\ref{lem:packing-peel}, and each group pays one closing edge. On an input without substitutions there are exactly $S-P_m$ closing edges. With substitutions there are at most $S$, because label $m$ switches to groups only on a suffix of its occurrences, whose packing number is at most $P_m$. The failed link may repeat one comparison. Repairs inside groups cost at most $5e$ comparisons, and peeling the chain costs one test per removed record plus one. Removed chain records and group mismatches are disjoint, so at most $e$ records need a dictionary lookup.

\paragraph{Dictionary.}
To obtain coefficient one on the ranking term, the dictionary searches by rank: each step compares the query with the representative of median rank in the remaining interval. With $j$ keys present, at most $\lceil\lgx(j+1)\rceil$ such comparisons find the first representative whose key is at least the query's key, and one reverse comparison decides equality. In an AVL tree~\cite{otAVL} with subtree sizes, selecting a rank takes $O(\log(j+1))$ word operations, and insertion at a known rank needs no comparisons. Inserting the seeds costs $\lgx(q!)+O(q)$ comparisons. The $t$th correction searches at most $q+t-1$ keys, so all corrections together cost at most $\lgx(Q!/q!)+O(e)$. Maximizing the clean cost over all seed orders replaces $P_m$ by $\min_cP_c$, which completes the upper bound. The algorithm uses $O(n+Q\log^2(Q+1))$ word operations on the family, $O(n\log^2(n+1))$ on arbitrary inputs, and $O(n)$ extra words.

\section{Lower bound}\label{sec:graph}
Fix an input and represent the transcript as a multigraph on the records, with one edge per comparison. Orient a true answer to $x<y$ as $x\to y$ and a false one as $y\to x$; keys never decrease along arcs. If the certified stable order puts $a$ before $b$, the transcript contains a directed path from $a$ to $b$: otherwise, ordering the strongly connected components topologically yields keys consistent with every answer in which $b$ has a smaller key than $a$. The argument uses only the certified order. Number the distinct keys of the input $1,2,\ldots$ in increasing order; these are their \emph{ranks}. The \emph{cycle rank} of a multigraph $G$ is $\beta(G)=|E(G)|-|V(G)|+c(G)$, where $c(G)$ counts connected components, isolated vertices included.

\begin{lemma}[Rank deadlines]\label{lem:rank-deadline}
Fix an input and a rank $r$ below the maximum. Let $h_r$ be a position such that positions $1,\ldots,h_r$ contain records of ranks $r$ and $r+1$, and choose positions of rank $r$ after $h_r+L$ whose successive distances exceed $L$. In the transcript of every correct sorter, each chosen position contributes one unit of cycle rank to a subgraph $H_r$ whose comparisons are charged to rank $r$ only, and these contributions add up over all ranks $r$.
\end{lemma}

\begin{figure}[tb]\centering\includegraphics[width=119mm]{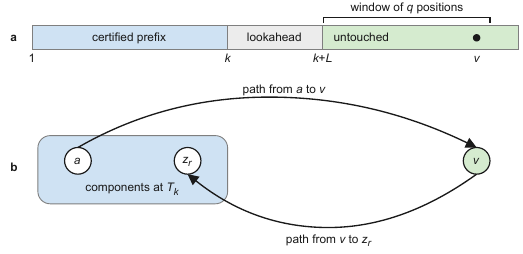}
\caption{The charge of Lemma~\ref{lem:rank-deadline}. \textbf{a}~At the deadline $T_k$ the prefix through $k$ is certified, positions in $(k,k+L]$ may have been compared, and the next chosen position $v>k+L$ is untouched. For a clean period (Lemma~\ref{lem:cycles}), every window of $q$ fresh positions contains one such $v$ for each rank. \textbf{b}~After the components of $H_r$ present at $T_k$ are contracted, the path from $a$ to $v$ and the path from $v$ to the sink $z_r$ close a directed cycle through $v$}\label{fig:proof}
\end{figure}

\begin{proof}
Let $A$ be the undirected multigraph of the final transcript restricted to comparisons between records of equal or adjacent ranks. Consecutive occurrences of one rank are joined by directed paths that stay within that rank, and the path between representatives of adjacent ranks contains a comparison across their boundary. Hence $A$ is connected. For each nonmaximal rank $r$, form $H_r$ from the $m_r$ records of rank $r$ and a sink $z_r$: keep the oriented comparisons within rank $r$, and redirect every comparison between ranks $r$ and $r+1$ from its rank-$r$ endpoint to $z_r$. Distinct graphs $H_r$ share no comparison. Each $H_r$ is connected at termination and has cycle rank $|E(H_r)|-m_r$. Comparing edge counts with spanning-forest sizes shows that $\beta(A)$ equals the sum of these cycle ranks plus the cycle rank of the subgraph on the maximal rank.

Fix representatives $a$ and $b$ of ranks $r$ and $r+1$ among positions $1,\ldots,h_r$ (Fig.~\ref{fig:proof}). Let $v$ be a chosen position, and let $k$ be the previous chosen position, or $k=h_r$ if $v$ is the first. At $T_k$, the stable order of the prefix through $k$ requires a path from $a$ to $b$; truncated at its first edge into rank $r+1$, it connects $a$ to $z_r$ in $H_r$. Since $v>k+L$, no comparison has involved $v$ by $T_k$. At $T_v$, the stable order places $a$ before $v$ before $b$, so the transcript contains paths from $a$ to $v$ and from $v$ to $b$; truncating the second gives a path from $v$ to $z_r$ in $H_r$. Contract the components of $H_r$ present at $T_k$ and keep the comparisons made after $T_k$. The two paths project to a closed directed walk through the singleton $v$ that starts and ends at the component of $a$. Shortening it yields a directed cycle through $v$; a cycle of two edges uses two distinct comparisons, since one arc has only one orientation. The cycle rank of the contracted graph equals the increase in the cycle rank of $H_r$, so this increase is at least one. For fixed $r$ these intervals are disjoint, and since the graphs $H_r$ are edge-disjoint, the charges for different ranks add even when their intervals interleave.
\end{proof}

\begin{proof}[Lower bound of Theorem~\ref{thm:packing}]
For each label, fix a maximum set of suffix positions with gaps larger than $L$; the choice is independent of the keys. If $e=0$, give the largest key to a label $m$ with $P_m=\min_cP_c$ and order the other $q-1$ seed keys by a uniformly random permutation. If $e>0$, replace the keys at the first $e$ suffix positions by $e$ new distinct keys above all seed keys, and order the $q$ seed keys and, independently, the $e$ new keys uniformly at random. The schedule is the same for all these inputs. Let $h=q+e$. Positions $1,\ldots,h$ contain a record of every eligible seed rank and of the next higher rank. For $e>0$ every seed rank is eligible, since the smallest new key is the upper neighbour of the largest seed key and need never recur. For $e=0$ every rank except that of $m$ is eligible.

Remove from the chosen sets of eligible labels all positions up to $h$ (at most $e$ in total) and then those in $(h,h+L]$ (at most one per label). Lemma~\ref{lem:rank-deadline} with $h_r=h$ now gives $\beta(A)\ge S-\mathbf1_{\{e=0\}}\min_c P_c-O(Q)$. Let $F$ be the number of comparisons between records whose ranks differ by at least two. Since $A$ is connected and spans all $n$ records, $C-(n-1)=\beta(A)+F$. The pattern of equal keys is fixed on this family, so only comparisons between distinct identities that have not been compared before carry information. By the decision-tree bound, a uniformly random rank assignment needs, in expectation, at least $\lgx((q-1)!)$ such comparisons if $e=0$ and $\lgx(q!\,e!)$ if $e>0$. At most $Q-1$ of them join adjacent ranks. Using $\lgx q\le q$ and $\lgx\binom Qq\le Q$, we obtain $\mathbb E F\ge\lgx(Q!)-O(Q)$. The deadline charge counts comparisons inside $A$ and the ranking charge counts comparisons outside $A$, so the two add. A worst input of the family costs at least the average, and the same distribution bounds the expected cost of randomized sorters.
\end{proof}

\begin{corollary}[Equal frequencies]\label{cor:template-separation}
There are pairs of nonperiodic schedules with the same label frequencies and the same $L$, both entirely correct ($e=0$), whose optimal worst-case costs are $n+o(n)$ and $2n-o(n)$, respectively.
\end{corollary}
\begin{proof}
Let $n=q+qb$, $L=q-1$, $q\to\infty$ and $\log q=o(b)$. In the first suffix, put the $b$ copies of each label together; then $P_c=\lceil b/q\rceil$. In the second, repeat the seed order for $b$ rounds and swap the last two positions. Before the swap each $P_c=b$, and changing one position changes the packing number of each affected label by at most one. Neither suffix has a period of at most half its length for large $q$ and $b$: a shift of the block word disagrees within its first block or at its first boundary, and a period of the perturbed word would have to be a multiple of $q$ on the long unchanged prefix and then fails at the swap. Both claims follow from Theorem~\ref{thm:packing} with $e=0$, since $\lgx(q!)=o(n)$.
\end{proof}

\section{Period learning}\label{sec:period}\label{sec:sharp}
Now no schedule is supplied. Suppose the first $q$ keys are distinct, key $q+1$ equals key $1$, and at most $e$ later keys differ from the periodic extension of the first $q$. The sorter knows none of $q$, the exceptional positions and the ranks. Let $T_{\rm per}$ be the optimal worst-case number of comparisons on this class, over sorters with lookahead $L$ that are correct on all inputs.

\begin{theorem}[Period staircase]\label{thm:sharp}
For $2\le q\le n-1$, $0\le e\le n-q-1$ and $0\le L<n$, let $Q=q+e$ and $d=1+\lfloor L/q\rfloor$. Uniformly in these parameters,
\[
T_{\rm per}=n-1+\lgx(Q!)+\frac{(q-\mathbf1_{\{e=0\}})n}{qd}+O(Q).
\]
A single deterministic sorter attains the upper bound for all parameter choices.
\end{theorem}

\begin{figure}[tb]\centering\includegraphics{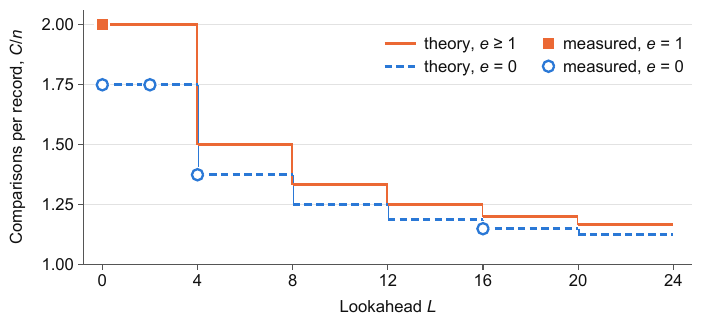}
\caption{Leading coefficient $1+(q-\mathbf1_{\{e=0\}})/(qd)$ of Theorem~\ref{thm:sharp}, with $d=1+\lfloor L/q\rfloor$, for $q=4$ as a function of the lookahead $L$: dashed for clean inputs ($e=0$), solid for inputs with at least one substitution ($e\ge1$). Open circles show the measured $C/n$ of the period-learning sorter on a clean input with $n=65{,}536$; the filled square shows it on an input with $n=32{,}768$ and one early new maximum ($e=1$)}\label{fig:stairs}
\end{figure}

\begin{proof}
Insert records into the dictionary in source order until the first repeated key. If it repeats the first record, the distinct keys seen so far propose a period, and the algorithm of Section~\ref{sec:alg} runs on the remaining positions with the periodic schedule. If another key repeats first, or no key repeats, the dictionary sort continues to the end. On the stated class, the seeds and the first return cost $\lgx(q!)+O(q)$ comparisons. After the seeds, each label occurs every $q$ positions, so a full group has $d$ members and $P_c=\lceil b_c/d\rceil=n/(qd)+O(1)$, where $b_c$ is the number of remaining occurrences of label $c$. The periodic schedule is only a prediction, and every equality is still verified by comparisons. For the lower bound, take the hard inputs from the proof of Theorem~\ref{thm:packing}, keeping the first return intact and placing the $e$ new keys from position $q+2$ on. Excluding the first return from the packing loses at most one chosen position, and the first usable prefix is $h=q+1+e$. The cycle and ranking charges then apply unchanged.
\end{proof}

For fixed $q$ and $e$ the error term is $O(1)$ for every integer budget $L$. At $L=0$ the leading coefficient is $2-1/q$ for clean inputs and $2$ for $e\ge1$: a single early new maximum gives every repeating rank, the old maximum included, an upper neighbour for the rest of the input (Fig.~\ref{fig:stairs}). More generally, for $q\ge4$ the excess over $n-1$ is of order $Q\log Q+nq/(L+q)$. The additive $O(Q)$ cannot absorb the first term: with $e$ new keys and all $Q!$ rank orders allowed, the paths within classes force at least $n-Q$ comparisons and ranking forces $\lgx(Q!)$ further comparisons on average, so the excess is at least $\lgx(Q!)-(Q-1)=\Omega(Q\log Q)$. Theorem~\ref{thm:sharp} gives the second term, since $d$ is within a factor of two of $(L+q)/q$. With plain AVL search in place of rank search, the same sorter keeps this order of comparisons and uses $O(n+q\log(q+1)+e\log(Q+1))$ word operations on the class, $O(n\log(n+1))$ on arbitrary inputs, and $O(n)$ extra words; the coefficient of $\lgx(Q!)$ may then exceed one.

\begin{lemma}[Clean period]\label{lem:cycles}
On every input that repeats a permutation of $q$ distinct keys without exceptions, every correct sorter with lookahead $L$ uses
\[
C-(n-1)\ \ge\ (q-1)\left\lfloor\frac{n-q}{L+q}\right\rfloor.
\]
\end{lemma}
\begin{proof}
For $j\ge0$ with $k=q+j(L+q)$ and $k+L+q\le n$, the window $k+L+1,\ldots,k+L+q$ contains each key exactly once, and no comparison has involved it by $T_k$. For each nonmaximal rank, choose its position in every window. The first choice exceeds $q+L$, and successive choices differ by at least $L+1$. Every rank and its upper neighbour occur among the first $q$ positions, so Lemma~\ref{lem:rank-deadline} with $h_r=q$ applies to all ranks at once (Fig.~\ref{fig:proof}a).
\end{proof}

\paragraph{Zero lookahead.} For $L=0$ there is an exact bound for each individual input. Let $I$ be the number of positions $j>1$ for which some earlier records $u,v$ satisfy $u\le x_j<v$. For such $j$, the stable insertion position of $x_j$ among the earlier records is interior, so at $T_j$ the transcript has a path into $x_j$ from its predecessor and a path out of $x_j$ to its successor, hence two distinct comparisons involving $x_j$. Every other $j>1$ needs one such comparison. These comparisons involve $x_j$ and earlier positions only, so distinct $j$ are charged distinct comparisons, and $C\ge n-1+I$. Fix an input $X$ and minimize $C(X)$ over all sorters that are correct on every input. This \emph{instance optimum} equals $n-1+I$: a sorter can hard-code the insertion slots of $X$, verify each slot by testing $\neg(x_j<p)$ for its predecessor $p$ and $x_j<s$ for its successor $s$ (one test at an end), and switch to ordinary insertion at the first failed test. On $X$ every test passes. The instance optimum is a benchmark that lets a sorter be tuned to one input; the algorithms of this paper run one program on all inputs.

\section{Successor prediction}\label{sec:threshold}
This section drops the periodic structure. Name the classes of equal keys in order of first appearance; the names carry no rank information. Call position $i+1$ a \emph{departure} from the class of $x_i$. The \emph{last-successor rule} predicts that a departure from class $u$ goes to the class reached by the previous departure from $u$, and makes no prediction at the first departure from $u$. Let $E$ be the number of departures, among the $n-1$, with a missing or wrong prediction; $E$ is a property of the input alone. A new class is never predicted, so $q\le E+1$ for a nonempty input with $q$ classes.

The count $E$ measures something different from first-order empirical entropy~\cite{gagieEntropy}. For $q\ge3$, take $k$ laps of $+1$ steps modulo $q$ followed by $k$ laps of $-1$ steps. Each class then has two successors, each seen $k$ times, so the first-order conditional entropy is one bit per departure. The last-successor rule makes exactly $2q$ mistakes, at the first departure and at the first reversed departure of each class, so the fraction of mistakes tends to zero as $k$ grows.

\begin{theorem}[Threshold]\label{thm:threshold}There is a stable sorter, correct on all inputs and with lookahead at most $\lceil\sqrt n\,\rceil$, that on every input with $q$ classes and $E$ mistakes uses
\begin{align*}
W&=O(n+E\lgx(q+1))\quad\text{word operations},\\
C&\le n+O\!\left(\sqrt{nq(E+1)}+E\lgx(q+1)\right)\quad\text{strict comparisons},
\end{align*}
and $O(n)$ extra words. Hence it sorts every input with $q(E+1)=o(n)$ using $n+o(n)$ comparisons and $O(n)$ word operations. Conversely, if $L(n)=o(\sqrt n)$, then every correct sorter with lookahead $L$ needs $2n-o(n)$ comparisons on some inputs with $q(E+1)=o(n)$. With zero lookahead, $2n+o(n)$ comparisons suffice on all such inputs.\end{theorem}

\paragraph{Algorithm.} The sorter keeps class representatives in an ordered dictionary and, for each known class, its last verified successor class in a table. It proposes a packet of up to $b$ positions by following the table from the current class, logging every table change so that it can be undone; the proposal stops before a missing prediction. A nonempty proposal is verified by one anchored equality circle (the first step of Lemma~\ref{lem:packing-peel}) per proposed class, so a successful packet costs at most its length plus its number of classes, and it is committed in source order. After a failure, the sorter undoes the logged changes, keeps the comparison results that remain valid, and determines the class of the next record directly: one or two comparisons check its prediction, and a dictionary lookup handles a miss. The table advances only on verified classes. Consequently the committed class history is independent of the speculation, and inside a correct prefix the proposals coincide with the replayed rule. A failed packet contains a genuine mistake somewhere in its range, possibly after its first position. Algorithm~\ref{alg:packets} summarizes the procedure.

\begin{algorithm}[tb]
\caption{Packets with an adaptive cap}\label{alg:packets}
\begin{algorithmic}[1]
\State commit the first record; $b\gets1$; $\hat q\gets1$; $D\gets1$; $B\gets\lceil\sqrt n\,\rceil$
\While{uncommitted records remain}
  \State follow the table for up to $b$ departures, logging each change, and stop before a missing prediction; let $a$ be the proposed length
  \If{$a>0$ and every equality circle passes}
    \State commit the $a$ records in source order; $b\gets\min(B,2a)$
  \Else
    \State undo the logged changes, keeping valid comparison results
    \State commit the next record by the scalar rule and update the table
    \State double $\hat q$ or $D$ if the number of classes or of mistakes plus one exceeds it
    \State $B\gets\lceil\sqrt{n\hat q/D}\,\rceil$, clipped to $[1,n]$; $b\gets1$
  \EndIf
\EndWhile
\end{algorithmic}
\end{algorithm}

The packet length doubles after each success, up to the current cap $B$, and returns to one after a scalar step. A failed packet of length $b>1$ is immediately preceded by a successful packet of length at least $b/2$, and failed packets of length one occupy distinct scalar positions, so the total length of all proposed packets is $O(n)$. A correct scalar prediction costs at most two comparisons; a missing or wrong one costs a dictionary lookup with $O(\lgx(q+1))$ comparisons and word operations, and there are at most $E$ of these. All other bookkeeping is linear in the total proposed length, which proves the bound on $W$.

\begin{lemma}[Cap interval]\label{lem:era}Consider an interval of $m$ consecutive committed positions that starts at a reset and ends just after a scalar step or at the end of the input. Suppose that the cap is $B$ throughout, that at most $\hat q$ class names occur, and that the interval contains $d$ mistakes. Then the packets starting in the interval use at most
\[m+O\big((d+1)B+\hat q m/B+d\lgx(q+1)\big)\]
comparisons, where the term $(d+1)B$ also covers rejected packets that extend beyond the interval.\end{lemma}
\begin{proof}Charge one comparison to each accepted position. A packet of full length $B$ needs at most $\hat q$ further comparisons to close its circles, and there are at most $m/B$ such packets. A rejected packet starts at most $B$ positions before a mistake inside it; if that mistake lies beyond the interval, the packet starts within $B$ of the right end. Charge a rejected packet of length $b>1$ to the successful packet immediately before it, which has length at least $b/2$ and is charged by no other rejection. Each charged packet lies within $2B$ of one of the $d$ mistakes or of the right end, so the rejected packets, including those of length one, have total length $O((d+1)B)$. A step without a proposal occurs only at a missing prediction.

It remains to bound the extra cost of successful packets shorter than $B$. After a reset the lengths double, so fewer than $2B$ positions pass before the cap is reached. Each reset occurs at the left end of the interval or, as shown above, within $B$ of a mistake or of the right end. Hence all these growth phases lie within distance $O(B)$ of the $d+2$ points, and together they cover $O((d+1)B)$ positions. A successful packet that stops early because the next prediction is missing ends at a mistake, where a scalar step follows, or at the end of the input, and it adds at most $B$ positions near that point. Packets shorter than $B$ cost at most one extra comparison per position. Each scalar step occurs at a missing prediction or after a failure and costs $O(1)$, plus a dictionary lookup at each mistake. Summing these charges proves the bound.\end{proof}

\begin{proof}[Proof of Theorem~\ref{thm:threshold}]
The sorter maintains power-of-two upper bounds $\hat q$ and $D$ on the number of classes seen and on the number of mistakes seen plus one. Both start at one; a scalar step that makes a count exceed its bound doubles that bound, and all verified information is kept. Successful packets introduce no class and no mistake, and each scalar step increases each count by at most one. An interval ends just after the scalar step that crosses a bound, so its charges involve at most $\hat q+1$ names and $D+1$ mistakes. The cap is $B=\lceil\sqrt{n\hat q/D}\,\rceil$, clipped to $[1,n]$. Since the number of classes seen is at most the number of mistakes plus one, $\hat q\le D$ and hence $B\le\lceil\sqrt n\,\rceil$. Every comparison involves a position at most $B-1$ beyond the first uncommitted position, or a verified representative.

Within one interval, apart from dictionary lookups, Lemma~\ref{lem:era} gives an excess of $O(DB+\hat qn/B)=O(\sqrt{n\hat qD})$, rounding included ($D\le2n$, $\hat q\ge1$). The product $\hat qD$ at least doubles from one interval to the next, so these square roots form a geometric sum of $O(\sqrt{nq(E+1)})$. Dictionary lookups add $O(E\lgx(q+1))$. The $O(\log n)$ integer square roots cost $O(\log n)$ word operations each, which is absorbed in $O(n)$. Clipping the cap to any fixed positive multiple of $\sqrt n$ changes the excess by a constant factor only. If $q(E+1)=o(n)$, then $E\lgx(q+1)=o(n)$ and the square-root term is $o(n)$. Without speculation, the same rule verifies each correct prediction with at most two comparisons and uses the dictionary on mistakes, which gives $2n+O(E\lgx(q+1))$ comparisons at zero lookahead.

For the converse, let $L=o(\sqrt n)$ and choose integers $q\to\infty$ with $L=o(q)$ and $q=o(\sqrt n)$, for instance a rounding of $\sqrt{(L+1)\sqrt n}$. Repeat a permutation of $q$ distinct keys. Each class has a fixed successor, so $E\le q$ and $q(E+1)=o(n)$. Lemma~\ref{lem:cycles} adds $(q-1)\lfloor(n-q)/(L+q)\rfloor=(1-o(1))n$ to $n-1$, for every order of the $q$ keys. More generally, if $L(n)$ is not $\Omega(\sqrt n)$, the same argument applies along a subsequence with $L/\sqrt n\to0$.\end{proof}

The implementation in Online Resource~1 provides both the packet algorithm and the scalar zero-lookahead version. The stronger learned predictor used as a control in Section~\ref{sec:experiments} votes among a small fixed set of prediction rules, in the spirit of weighted majority~\cite{weighted,otHerbsterWarmuth}; Theorem~\ref{thm:threshold} needs only the single rule above.

\section{Related work}\label{sec:related}
Munro and Spira~\cite{otMunroSpira} sort multisets using their multiplicities, and Gagie~\cite{gagieEntropy} bounds the comparisons needed for sequences of low empirical entropy, using preceding keys as context. Gagie and Nekrich~\cite{otGagieNekrich} study online stable sorting, in which each item's position among its predecessors must be determined before the next item is processed; this is our deadline at $L=0$. They separate ternary comparisons, which can report equality, from strict binary ones. Their tight bound of $(H+1)n\pm o(n)$ ternary comparisons, with $H$ the entropy of the key frequencies, uses equality answers; with a strict comparator each equality costs two comparisons. We extend the online obligation to a lookahead horizon $L$ and determine its price above $n-1$ for every schedule. It is folklore that a stable insertion between two earlier records needs a comparison with each of them; our lower bound instead combines cycles forced at successive deadlines, counted separately for each rank, with the cost of ranking.

Adaptive sorting exploits other forms of order: runs and presortedness~\cite{barbaynav,sepPowersort,multiway}, multiplicities combined with runs~\cite{synergy}, and galloping in natural merge sorts~\cite{sepGalloping}. Van der Hoog, Rotenberg and Rutschmann~\cite{adaptiveBST} relate presortedness measures, defined through temporal and rank distances, in a hierarchy. These measures and ours capture different structure: a monotone sequence of distinct keys is cheap for a run-based sorter and expensive for a dictionary, whereas our cost depends on where repeated identities occur relative to the deadlines. Ellert and Fischer~\cite{runs} find all runs of a string over a general ordered alphabet in linear time, so detecting a period is easy. The cost studied here comes from certifying stable prefixes, which can approach two comparisons per record even when every occurrence is predicted correctly.

Sorting under partial information~\cite{otFredman,kahn,cardinal,partial} starts from a partial order whose relations are already established; Haeupler et al.~\cite{partial} give a fast and simple algorithm for this setting. A label in our model establishes no relation, so every predicted equality must still be verified. Bai and Coester~\cite{certbaicoester} sort with predictions in the form of approximate positions or a cheap comparator that may err. Our advice predicts identities, says nothing about the ranks of the seeds, and must be verified before a positional deadline; Corollary~\ref{cor:template-separation} shows that perfect advice with equal label frequencies can still lead to different costs. The building blocks, namely interval packing, ordered dictionaries~\cite{otAVL} and natural merging, are standard; the contribution lies in the matching bounds.

\section{Experiments}\label{sec:experiments}
We count $C$, the total number of strict comparisons between original records, including discovery, failed guesses, verification, repair and fallback. All methods sort the same immutable inputs, and every output is checked against the stable order of the source IDs. Runs at several budgets on one array are paired observations. We measure comparisons only: the inputs are designed to test the predictions of the theorems, and running time is outside the scope of this study.

\paragraph{Packing.} We fixed two schedules of length 32,768 in which each of eight labels occurs 4,096 times. One shuffles the labels within short rounds; the other places them in long irregular blocks. Their shortest periods are 32,768 and 32,767, so neither is periodic. In each schedule, the largest seed key was given to a label $m$ with minimum $P_c$ at $L=32$, and the inputs then stayed fixed for all budgets, so at other budgets $P_m$ may exceed $\min_cP_c$.

\begin{table}[tb]\centering\caption{Lookahead sweep on the two schedules. $S$ is the sum of the eight packing numbers, $P_m$ the packing number of the label of the largest key, and $C$ the measured number of comparisons}\label{tab:packing}
{\small\setlength{\tabcolsep}{4pt}\begin{tabular}{@{}rrrrrrr@{}}\toprule &\multicolumn{3}{c}{Rounds} & \multicolumn{3}{c}{Blocks}\\\cmidrule(lr){2-4}\cmidrule(l){5-7}$L$ & $S$ & $P_m$ & $C$ & $S$ & $P_m$ & $C$\\\midrule
0 & 32,760 & 4,095 & 61,445 & 32,760 & 4,095 & 61,449 \\
1 & 32,231 & 4,016 & 60,995 & 16,455 & 2,057 & 47,182 \\
7 & 21,559 & 2,697 & 51,642 & 4,231 & 529 & 36,486 \\
8 & 20,023 & 2,513 & 50,290 & 3,735 & 467 & 36,052 \\
15 & 12,976 & 1,620 & 44,136 & 2,190 & 274 & 34,700 \\
16 & 12,425 & 1,555 & 43,650 & 2,078 & 260 & 34,602 \\
31 & 7,239 & 905 & 39,114 & 1,158 & 145 & 33,797 \\
32 & 7,066 & 879 & 38,967 & 1,128 & 141 & 33,771 \\
33 & 6,878 & 859 & 38,799 & 1,112 & 139 & 33,757 \\
63 & 3,849 & 483 & 36,146 & 630 & 79 & 33,335 \\
127 & 1,989 & 248 & 34,521 & 382 & 48 & 33,118 \\
32,767 & 8 & 1 & 32,787 & 8 & 1 & 32,791 \\
\bottomrule\end{tabular}}\end{table}
\begin{table}[tb]\centering\caption{Packing numbers of the eight labels, in a fixed label order, at four budgets. Online Resource~1 lists them for all twelve budgets}\label{tab:pc}
{\small\setlength{\tabcolsep}{3pt}\begin{tabular}{@{}rlrrrrrrrr@{}}\toprule $L$ & Schedule & $P_0$ & $P_1$ & $P_2$ & $P_3$ & $P_4$ & $P_5$ & $P_6$ & $P_7$\\\midrule
7 & Rounds & 2,687 & 2,702 & 2,703 & 2,676 & 2,697 & 2,705 & 2,706 & 2,683 \\
7 & Blocks & 529 & 529 & 529 & 529 & 529 & 529 & 528 & 529 \\
8 & Rounds & 2,500 & 2,509 & 2,503 & 2,486 & 2,513 & 2,518 & 2,492 & 2,502 \\
8 & Blocks & 467 & 467 & 466 & 467 & 467 & 467 & 467 & 467 \\
31 & Rounds & 904 & 905 & 905 & 902 & 905 & 906 & 906 & 906 \\
31 & Blocks & 145 & 145 & 144 & 145 & 145 & 145 & 144 & 145 \\
33 & Rounds & 864 & 861 & 855 & 858 & 859 & 862 & 861 & 858 \\
33 & Blocks & 139 & 139 & 139 & 139 & 139 & 139 & 139 & 139 \\
\bottomrule\end{tabular}}\end{table}

On a clean schedule the algorithm pays for the seeds, one edge for each of the $n-q$ suffix records, and exactly $S-P_m$ closing edges. Every entry of Table~\ref{tab:packing} matches this formula exactly, with seed costs 20 for rounds and 24 for blocks. At $L=32$, rounds take 38,967 comparisons and blocks 33,771; without the seed costs the difference is $(7066-879)-(1128-141)=5200$. At $L=0$ every occurrence closes its own group except those of the maximum, and only the four-comparison difference in seed costs remains; at $L=n-1$ each nonmaximal label needs a single closing edge. Each $P_c$ was recomputed from the schedule alone, independently of the sorter (Table~\ref{tab:pc}). The maximality of greedy packing and the deletion inequality used in the lower bound were also checked exhaustively on 236,196 small combinations of schedule, budget and errors.

The same inputs yield lower bounds that hold for every correct sorter. For each nonmaximal rank $r$, start at the shortest prefix containing ranks $r$ and $r+1$, and greedily choose occurrences of $r$, each more than 32 positions after the previous choice or the prefix. Lemma~\ref{lem:rank-deadline} gives 6,180 disjoint charges for rounds and 986 for blocks, hence lower bounds of 38,947 and 33,753 at $L=32$. The measured counts exceed them by 20 and 18 comparisons.

\paragraph{New maximum.} Without labels, we repeat $(2,0,3,1)$ to length 32,768; a second input differs only in its sixth record, which is a new maximum. At $L=0$ the period-learning sorter of Theorem~\ref{thm:sharp} uses 57,344 and 65,538 comparisons. Lemma~\ref{lem:rank-deadline} gives lower bounds of 57,339 and 65,529 for these inputs. The instance optimum $n-1+I$ of Section~\ref{sec:period} is sharper: the inputs have 24,574 and 32,764 interior insertions, so the optima are 57,341 and 65,531, and the sorter is within 3 and 7 comparisons of them. One early new key thus raises the cost by 8,194 comparisons, close to the $n/4=8{,}192$ predicted by Theorem~\ref{thm:sharp}; in the second input the original maximum alone accounts for 8,191 rank-deadline charges (Fig.~\ref{fig:stairs}).

\paragraph{Same advice.} On the two schedules of Table~\ref{tab:packing} at full lookahead, we gave a natural merge sort the same labels; like our sorter, it pays for the comparisons that order the seeds. It buckets records by the predicted rank of their label and lets CPython's natural merge repair the result. Each comparison of two records costs one strict key comparison, oriented by source IDs, and comparisons between seeds are reused. On the clean inputs, both programs use 32,787 comparisons on rounds and 32,791 on blocks. With one early new maximum, the template sorter uses 32,793 versus 32,814 on rounds and 32,797 versus 32,807 on blocks. With wrong advice the merge is more robust: when all suffix labels are rotated, the template sorter uses 204,778 comparisons versus 33,447, and when the seeds repeat, 138,945 versus 44,309. Wrong advice keeps the output correct but can be expensive.

\paragraph{Ablations.} Our panel has 14 arrays: clean repeated permutations with $q=4$, 17 and 257, perturbed versions of them, four arrays with $q=91$, and two fields of a real music corpus~\cite{bach}. Together they give 70 array--budget pairs, 14 of them with full lookahead. Three programs isolate the ingredients of the algorithm. All-circles verifies equality for every class, the largest included. Top-AVL handles the largest class with a chain and searches the AVL tree directly. Top-Median, the algorithm of Theorem~\ref{thm:sharp}, also searches by median rank. Table~\ref{tab:panel} compares them at equal budgets and against unrestricted controls.

\begin{table}[tb]\centering\caption{Complete sorts: numbers of array--budget pairs on which the first method uses fewer/equal/more comparisons than the second. ``Best'' is the smallest count among all unrestricted controls on the same input, a per-input oracle}\label{tab:panel}
{\small\setlength{\tabcolsep}{4pt}\begin{tabular}{@{}lrr@{}}\toprule Methods & All 70 budgets & Full access (14)\\\midrule
Top-AVL vs All-circles, equal $L$ & 51/16/3 & 7/4/3\\
Top-Median vs Top-AVL, equal $L$ & 43/24/3 & 9/4/1\\
Top-Median vs All-circles, equal $L$ & 67/0/3 & 13/0/1\\
Top-Median vs $\mathrm{M4}(24)$, and vs QM & 70/0/0 & 14/0/0\\
Top-Median vs Best & 16/4/50 & 8/4/2\\\bottomrule\end{tabular}}\end{table}

At $n=65{,}536$, $q=4$ and $L=0$, the top chain alone reduces 131,073 comparisons to 114,690 in both Top variants, saving exactly 16,383 closing edges. On the 70 pairs, staggered grouping beats grouping in consecutive blocks at equal $L$ 26 times and ties 44 times. At $q=91$, $n=32{,}768$ and full lookahead, an earlier method that abandons its prediction after the first failed group rises from 33,338 comparisons on the clean input to 271,727 after one new key, whereas local repair (Lemma~\ref{lem:packing-peel}) uses 33,350, twelve more than on the clean input. These ablations isolate the effects of the top chain, local repair and group scheduling.

\paragraph{Controls.} The unrestricted controls see the whole input. They are CPython's list sort~\cite{python}; the M4(24) galloping policy~\cite{sepGalloping} on binary Powersort~\cite{sepPowersort}; a QuickMergesort~\cite{otQuickX} with growing samples and binary insertion at the base; a learned predictor that votes among five history rules; a chronological higher-order comparator; and a natural merge sort that receives the same predicted positions. All controls are our stable indirect adaptations of the published methods, and all treat keys as opaque.

\paragraph{Full lookahead.} For $n=32{,}768$, $q=91$ and $e=0$, 1, 32 and 1,024, Top-Median uses 33,322, 33,334, 33,661 and 46,650 comparisons. The best unrestricted controls use 33,337, 33,390, 34,989 and 85,098, and the best of all other programs, our earlier versions and ablations included, uses 33,337, 33,350, 33,688 and 46,992. At $e=1{,}024$ the margin is 342 comparisons over the best other program and 38,448 over the best control. The natural merge with predicted positions is the strongest control: with it included, the record of All-circles against the best control at full lookahead changes from 12/0/2 to 5/0/9. On the two fields of the Bach Choral Harmony data~\cite{bach} (5,665 events), the best multiset-sorting control~\cite{otMunroSpira} is better: Top-Median uses 40,582 versus 25,018 comparisons on the chord field and 28,427 versus 23,831 on the bass field.

\paragraph{Nonperiodic inputs.} For Theorem~\ref{thm:threshold} we built inputs that pass through seven regimes, stepping by 1, 3, 7, 5, 1, 7 and 3 modulo $q$; the current key carries over at each of the six changes. Each input has shortest period $n$ and exactly $E=7q$ mistakes. With $q$ and the number of changes fixed, quadrupling $n$ brings $C/n$ of the adaptive algorithm closer to one, while the zero-lookahead version stays near two (Table~\ref{tab:threshold}). The full-cap version uses the same predictor with unlimited packet length; depending on the input, it is better or worse than the adaptive cap.
\begin{table}[tb]\centering\caption{Comparisons per record, $C/n$, on nonperiodic inputs with $E=7q$ mistakes. ``Cap/used'' gives the adaptive cap and the largest lookahead used; the scalar version uses zero lookahead}\label{tab:threshold}
{\small\setlength{\tabcolsep}{4pt}\begin{tabular}{@{}rrrrrrr@{}}\toprule $n$ & $q$ & $E$ & Scalar & Adaptive & Cap/used & Full cap\\\midrule
65,536 & 8 & 56 &2.0020&1.0892&256/181&1.1105\\65,536 &16&112&2.0063&1.1753&256/181&1.0900\\
262,144 &8&56&2.0005&1.0426&512/362&1.0818\\262,144&16&112&2.0016&1.0844&512/362&1.0610\\\bottomrule\end{tabular}}\end{table}

\section{Reproducibility}\label{sec:artifact}
\paragraph{Online Resource~1.} Online Resource~1 (\texttt{ESM\_1.zip}) contains the implementations of all sorters and controls, every input of Section~\ref{sec:experiments}, the scripts that rerun the experiments, and the logs of our last run. Each input is stored as raw 64-bit keys together with its stable sorted order, given by source IDs; the schedules of Table~\ref{tab:packing} are stored as label files, and the official UCI release of the music data~\cite{bach} is included. The file \texttt{README.md} maps every script to the section, table or figure that uses it.

\paragraph{Rerun.} The command \texttt{python -B run\_all.py} reruns all experiments and finite checks in about a minute, rewrites the logs and redraws Fig.~\ref{fig:stairs} from them. It needs Python~3.12 with ReportLab and a C++20 compiler for the three native controls. Because CPython's \texttt{list.sort} compares differently in different versions, that control runs under CPython~3.13.5, the version used for its counts. Every sorter accesses keys only through a strict comparator that counts its calls, and every run checks that the output is the stable sorted order and that the reported count equals the number of calls. A final script compares 237 numbers printed in Section~\ref{sec:experiments} and in this section with the rerun; all of them agree.

\paragraph{Inputs.} To regenerate the four arrays with $q=91$, use zero-based positions, $n=32768$ and $a=q+1$. Draw a descending Fisher--Yates shuffle $p$ of $0,\ldots,q-1$ with SplitMix64 from initial state $2983401$; at swap step $i$, reject 64-bit outputs below $2^{64}\bmod(i+1)$ and reduce the next accepted value modulo $i+1$. Start with $x_i=65536\, p_{i\bmod q}$. For $j=0,\ldots,e-1$, replace $x_{a+\lfloor(j+1)(n-a)/(e+1)\rfloor}$ by $65536((37j+13)\bmod q)+j+1$, for $e=0,1,32,1024$. In the four nonperiodic successor tests, the six change points lie at fractions $7,19,31,52,68,86$ over 101 of the input. All inputs are included in Online Resource~1.

\paragraph{Finite checks.} A finite minimax computation over all weak orders with $n\le5$ yields, for 36 settings, the optimal worst-case number of comparisons together with a decision tree and an adversary certificate; for $n=5$ and $q=2$, for example, the optimal counts at $L=0,1,2,4$ are $6,6,5,5$.

\paragraph{Use of AI tools.} Claude Opus~5.5 (Anthropic) assisted the author in writing, organizing and refactoring the code in Online Resource~1. The algorithms, proofs and experiments are the author's own. All experiments were rerun with this code, and the script described above confirms that every number it checks agrees with the paper. The author reviewed the code and takes full responsibility for it and for the content of this paper.

\section{Conclusion}
With a strict comparator and prefix deadlines, occurrence packing determines what it costs to use predictions of repeated keys. Clustered and interleaved recurrences with the same frequencies differ by almost $n$ comparisons, and a single new maximum removes the saving at the top. The results concern comparison counts in this model. If labels can be trusted as key identities, sorting the seeds suffices, and if keys have numeric encodings, counting or radix sorting applies. Three questions remain open: extending the adaptive bound of Theorem~\ref{thm:sharp} to substitutions within the first $q+1$ records, reducing the additive $O(q+e)$ term, and attaining the ranking term with less dictionary work. The music data and the wrong-advice examples of Section~\ref{sec:experiments} show that the method complements general-purpose library sorts rather than replacing them.

\section*{Supplementary information}
Online Resource~1 (\texttt{ESM\_1.zip}) was submitted with the manuscript to \emph{Algorithmica}. It contains the implementations of all sorters and controls, all inputs, the scripts that rerun every experiment and compare the results with the numbers in this paper, and the logs of the last run (Section~\ref{sec:artifact}).

\section*{Statements and Declarations}
\paragraph{Funding.} No funding was received for conducting this study.

\paragraph{Competing interests.} The author has no relevant financial or non-financial interests to disclose.

\paragraph{Ethics approval and consent to participate.} Not applicable.

\paragraph{Consent for publication.} Not applicable.

\paragraph{Data availability.} All inputs, the scripts that rerun the experiments and the resulting logs are in the journal submission's Online Resource~1 (Section~\ref{sec:artifact}). The music data are from the UCI Bach Choral Harmony dataset~\cite{bach} (CC BY 4.0), whose original release is included. All other inputs are synthetic.

\paragraph{Materials availability.} Not applicable.

\paragraph{Code availability.} The implementations and the scripts that rerun the experiments and compare the results with the numbers in this paper are in the journal submission's Online Resource~1.

\paragraph{Use of generative AI.} Claude Opus~5.5 (Anthropic) assisted in writing and refactoring the code in Online Resource~1 (Section~\ref{sec:artifact}). The author takes full responsibility for the content of this paper.

\paragraph{Author contributions.} Shunqi Lu conceived the study, designed the algorithms, proved the results, wrote the code, conducted the experiments, prepared the figures and wrote the manuscript.


\end{document}